\documentclass[aps,prx,superscriptaddress,floatfix,onecolumn]{revtex4-2}
\usepackage{amsmath,amsfonts,amssymb,graphicx,color}
\usepackage{tikz}
\usetikzlibrary{arrows.meta,positioning}
\usepackage{amsthm}
\usepackage[hidelinks]{hyperref}

\newtheorem{theorem}{Theorem}
\newtheorem{proposition}[theorem]{Proposition}

\newtheorem{definition}[theorem]{Definition}

\providecommand{\Tr}{\operatorname{Tr}}

\begin{document}

\title{Coherent inter-layer data in quantum neural networks:\\
a block-diagonal kernel architecture and its convolutional realization}

\author{Yu Huang}
\affiliation{School of Physics, Anhui University, Hefei, 230601, China}
\author{Jun Zhang}
\affiliation{School of Physics, Anhui University, Hefei, 230601, China}		
\author{Ming Yang}
\email{mingyang@ahu.edu.cn}
\affiliation{School of Physics, Anhui University, Hefei, 230601, China}
\affiliation{Leibniz International Joint Research Center of Materials Sciences of Anhui Province, Anhui University, Hefei, 230601, China}

\begin{abstract}
	In hybrid architectures with classical inter-layer interfaces, intermediate features are measured into classical numbers and re-encoded for the next layer, incurring data-loading costs and discarding amplitude-level information at each such boundary. We construct a layer architecture in which this quantum--classical--quantum round trip is absent. A batch of indexed, complex-valued data items is amplitude-encoded together with an index register; every layer operation is block diagonal in the index basis, so one query applies the layer to all items at once, while a channel register collects the kernel index; the layer output is an amplitude-encoded feature map, ready for the next layer. The architecture inherits a resource accounting from the dephasing-gap theory of one-shot quantum decisions. Within the binary-readout model this accounting is exact: index coherence is not used inside the layer, arithmetic is carried by interference within each index block, and measuring and re-encoding a boundary incurs the information loss characterized by \(g\). A global post-selection on the channel register supplies an $\ell^2$-normalization nonlinearity; its success probability is a spectral property of the data---an $N$-independent constant for i.i.d.\ patch ensembles, $\approx0.8$ per layer in our smoothed-noise ensemble---and we prove that no fixed data-independent unitary or isometry can perform the stated coherent per-item extraction for \(d\ge3\). As the realization we construct a quantum parallel convolutional layer, analyze its three layer-boundary choices exactly, and demonstrate that the layer output is quantum data: in a six-qubit pyqpanda experiment on $4\times4$ MNIST, all 16 convolution results appear as amplitudes of the output state, with unit fidelity to the amplitude-level tensor; a separate amplitude-level two-layer comparison with full-amplitude data shows no accuracy loss beyond \(0.1\) percentage point in our six runs for the coherent boundary---the benefit is the absence of re-encoding overhead, not an accuracy advantage.
\end{abstract}

\maketitle

\section{Introduction}

Coherence and interference are central physical resources in quantum algorithms \cite{biamonte2017}. A common strategy is to lift a classical algorithm to a coherent quantum version, hoping that superposition and interference yield an advantage. For a given architecture, however, it is often unclear which coherence is actually used, what it buys, and what it costs when it is destroyed by measurement or re-encoding. Classical data add a further bottleneck because loading and re-encoding are expensive \cite{cerezo2021,schuld2019,havlicek2019}. Quantum-native data avoid this round trip \cite{huang2022}. The ambiguity is especially visible in quantum convolutional networks, where coherent convolution, pooling, and readout are combined without a common accounting of the coherence they consume.

Coherent quantum convolution has been implemented with QRAM-based inner-product estimation \cite{kerenidis2020}, generalized quantum convolution that writes filter overlaps into position amplitudes \cite{jeng2023}, and coherent convolution--pooling--fully-connected pipelines \cite{mqcc2024}. These works establish quantum parallel convolution and multichannel feature extraction. They do not, however, make the record-versus-within-record coherence distinction, nor do they provide a decision-theoretic dephasing-gap accounting of information loss at layer boundaries. The presence of coherence in a circuit therefore does not by itself identify where an advantage comes from.

Building on the index-register framework for one-shot quantum classification \cite{records} and the dephasing-gap theory of readout \cite{gapletter}, we develop a \emph{data $+$ record architecture} for quantum neural layers. The input is a joint state of a data register \(D\) and a record register \(R\),
\begin{equation}
	|\Psi_{\rm in}\rangle=\sum_i\sqrt{\tilde p_i}\,|\psi_i\rangle_D|i\rangle_R,
\end{equation}
where \(R\) is a classical index and \(\tilde p_i\) is the normalized weight of item \(i\). Coherence between different records is never used as a resource inside the layer. The computational resource is the coherence within each record, between the data and channel registers. A channel register \(F\) carries the kernel label, and a data-independent kernel-basis change \(U_d=\sum_j|j-1\rangle_F\langle\phi_j|_D\) maps the data coherence into channel amplitudes. The index supplies parallelism; the data and channel registers carry the arithmetic.

The separation also makes the role of coherence computable. For a binary decision with prior-weighted class difference \(\Delta\), the dephasing gap
\begin{equation}
g=\tfrac12\bigl(\|\Delta\|_1-\|\Phi(\Delta)\|_1\bigr)
\label{eq:gap}
\end{equation}
is the exact excess error incurred by any readout that commutes with the dephasing (pinching) map \(\Phi\) of an index basis; it obeys a closed blockwise interference law \cite{gapletter}. Here \(g\) is not a universal measure of quantum advantage. It quantifies what dephasing destroys at a decision boundary. At a post-selected boundary whose kernel basis is aligned with the data's second-moment eigenbasis, the success probability obeys the spectral law \(P_j=\lambda_j/\sum_k\lambda_k\), so the repetition overhead of the post-selected interface is tied to the data spectrum rather than to the image size. For a mean-response threshold decision, the coherent architecture also yields a provable query separation: \(O(1/\delta)\) quantum queries versus \(\Omega(1/\delta^2)\) classical randomized queries on a bounded hard subfamily. The framework therefore does not assert an advantage from coherence; it exposes the quantities that determine it.

QPCNN is the instance: a quantum parallel convolutional layer. A single block-diagonal kernel-basis change acts on all \(N\) patches at once, so all \(K\) kernel responses---the full \(N\times K\) convolution tensor---are produced in one query and stored as amplitudes in the channel register; unlike single-filter implementations, all \(K\) responses coexist in one output state. A global post-selection then supplies the normalization nonlinearity, and the resulting amplitude-encoded feature map passes to the next layer without any classical feature value. The contribution of QPCNN is the parallel, all-patches-at-once form enabled by the data+record architecture, together with its coherence accounting. QPCNN is also not a variational QCNN in the sense of Cong, Choi, and Lukin \cite{cong2019}.

Our results are as follows. We define the block-diagonal coherent layer and show that its index register carries no coherence resource (Sec.~\ref{sec:framework}). We give an exact coherence accounting in the binary-readout model, including the dephasing gap and the spectral law for post-selection (Sec.~\ref{sec:coherence}). We construct QPCNN and show that its multichannel structure is endogenous to the kernel-basis change (Sec.~\ref{sec:qpcnn}). We prove a no-go theorem for coherent per-item extraction and a quadratic query separation on a bounded hard subfamily of circuit-structured data (Sec.~\ref{sec:complexity}). We verify the spectral law with a fixed basis learned on a disjoint training set, demonstrate the full convolution tensor on a six-qubit pyqpanda statevector experiment, and compare coherent and hybrid two-layer boundaries at the amplitude level (Sec.~\ref{sec:num}). Detailed proofs are collected in Apps.~\ref{app:nogo}--\ref{app:query}.

\section{The block-diagonal coherent layer}
	\label{sec:framework}
	
	A layer design that avoids classical readout must meet two requirements. It must act on all data items in parallel, because otherwise one query cannot process the whole batch. It must also leave the output in a form that the next layer can consume directly, because any measurement at the boundary would reintroduce the quantum--classical--quantum round trip. These requirements suggest a register architecture. We store the items in a data register and label them in an index register. Since the index is a classical label, inside the layer we never use coherence between different index values. All arithmetic is performed by coherence within each index block.

	\medskip\noindent\textbf{Encoding and the index register.}
	
	Let the data be a batch of items $i=1,\dots,N$, each a complex data vector $a_i\in\mathbb C^{d}$ (real-valued data, such as grayscale image patches, is the special case $a_i\in\mathbb R^{d}$). Each item is amplitude-encoded,
	\begin{equation}
	|\psi_i\rangle=\frac{1}{\sqrt{p_i}}\sum_{x=1}^{d}a_{i,x}\,|x\rangle_D,
	\qquad
	p_i=\sum_x |a_{i,x}|^2 ,
	\label{eq:encoding}
	\end{equation}
	on a data register $D$ of $\lceil\log_2 d\rceil$ qubits, and the $p_i$ are normalization constants. Patches with $p_i=0$ are excluded; in the six-qubit experiment below every patch is shifted by 0.02 for this reason. The normalization is the 2-norm, and every inner product below is Hermitian. The batch is assembled into the purified mixture
	\begin{equation}
	|\Psi_{\rm in}\rangle=\sum_{i=1}^{N}\sqrt{\tilde p_i}\;|\psi_i\rangle_D\otimes|i\rangle_R,
	\qquad
	\tilde p_i=\frac{p_i}{\sum_j p_j},
	\label{eq:record}
	\end{equation}
	where $R$ is the \emph{index} register of $\lceil\log_2 N\rceil$ qubits. Eq.~\eqref{eq:record} is a purification of the statistical mixture $\sum_i\tilde p_i|\psi_i\rangle\langle\psi_i|$, so that tracing out $R$ returns the mixture. As shown in Sec.~\ref{sec:coherence}, every operation we apply commutes with index dephasing, so the purified and mixed forms are operationally equivalent for all block-diagonal readouts.

\medskip\noindent\textbf{Block-diagonal layer operations.}

	\begin{definition}[Block-diagonal layer]
	A layer operation is \emph{block-diagonal} if it is block diagonal in the index basis,
	\begin{equation}
	\mathcal U=\sum_{i=1}^{N}(U_i)_D\otimes|i\rangle\langle i|_R .
	\label{eq:committed}
	\end{equation}
	$\mathcal U$ is unitary whenever every $U_i$ is unitary. Non-unitary layer elements (pooling, activation) are implemented as two-outcome instruments $\{P_i,P_i^f\}$ with $P_i^\dagger P_i^{}+P_i^{f\dagger}P_i^f=I$ per index block, via an ancilla dilation or linear-combination-of-unitaries construction.
	\end{definition}
	
	Within each index block, the data is transformed into a \emph{kernel basis} $\{|\phi_j\rangle\}_{j=1}^{d}$---any orthonormal basis of the data space, whose elements are the layer's trainable parameters---by the data-independent unitary
	\begin{equation}
	U_d=\sum_{j=1}^{d}|j-1\rangle_F\langle\phi_j|_D,
	\qquad
	U_d|\psi_i\rangle=\sum_{j=1}^{d}c_{ij}\,|j-1\rangle_F,
	\qquad
	c_{ij}=\langle\phi_j|\psi_i\rangle ,
	\label{eq:kernel}
	\end{equation}
	where $F$ is the \emph{channel} register. The channel value $j$ labels the kernel associated with branch \(j\), and the branch amplitude $c_{ij}$ is the response of item $i$ to kernel $j$. Here and below, the kernel states are expanded in the computational basis as $|\phi_j\rangle=\sum_x w_x^{(j)}|x\rangle$, with $w_x^{(j)}=\langle x|\phi_j\rangle$ the kernel coefficients, and the data amplitudes are $a_{i,x}=\sqrt{p_i}\,\langle x|\psi_i\rangle$. The map $U_d$ is a change of basis to the kernel basis. We call it the \emph{kernel-basis change}.
	
	Thus, one block-diagonal query on the batch \eqref{eq:record} produces
	\begin{equation}
	|\Psi_{\rm out}\rangle
	=\sum_{i=1}^{N}\sqrt{\tilde p_i}\sum_{j=1}^{d}c_{ij}\,|j-1\rangle_F\otimes|i\rangle_R .
	\label{eq:feature}
	\end{equation}
	All responses of the layer are simultaneously present as amplitudes of a single state, which we call the \emph{feature state}. It is the amplitude-encoded feature map consumed by the next layer. The amplitudes $c_{ij}$ are computed by interference within each index block. Section~\ref{sec:coherence} makes this precise.
	
	\begin{figure}[t]
	\centering
		\begin{tikzpicture}[font=\small, scale=1.10, transform shape,
	 reg/.style={draw, rounded corners, minimum width=2.4cm, minimum height=0.65cm, align=center},
	 op/.style={draw, fill=gray!12, minimum width=3.8cm, minimum height=1.15cm, align=center},
	 iface/.style={draw, dashed, align=center, minimum width=3.6cm, minimum height=0.95cm, text width=3.3cm},
	 arr/.style={-{Stealth[length=2mm]}, thick}]
	\node[reg] (D) at (0,1.8) {data $D$: $|\psi_i\rangle$};
	\node[reg] (R) at (0,0.8) {index $R$: $|i\rangle$};
	\node[op] (U) at (3.9,1.2) {block-diagonal\\ kernel-basis change $\mathcal U$};
	\node[op] (S) at (8.2,1.2) {feature state\\ all $c_{ij}$ as amplitudes};
	\node[reg] (F) at (8.2,2.9) {channel $F$: $|j{-}1\rangle$};
	\node[iface] (Ia) at (13.2,2.9) {(a) coherent pass-through\\ next layer};
	\node[iface] (Ib) at (13.2,1.2) {(b) global post-selection\\ $P_S$, nonlinearity};
	\node[iface] (Ic) at (13.2,-0.5) {(c) dephased readout\\ pays $g$};
	\draw[arr] (D.east) -- (U.170);
	\draw[arr] (R.east) -- (U.190);
	\draw[arr] (U.east) -- (S.west);
	\draw[arr] (S.east) -- (Ia.west);
	\draw[arr] (S.east) -- (Ib.west);
	\draw[arr] (S.east) -- (Ic.west);
	\end{tikzpicture}%
	\caption{The block-diagonal coherent layer. A batch of items is amplitude-encoded on the data register $D$ with an index register $R$; a single block-diagonal kernel-basis change $\mathcal U$ [Eq.~\eqref{eq:committed}] produces the feature state \eqref{eq:feature}, in which the channel register $F$ indexes the kernel (channel). The layer boundary offers three interfaces, whose costs are quantified exactly in Secs.~\ref{sec:coherence} and \ref{sec:complexity}: coherent pass-through, global post-selection (success probability $P_S$, supplying the normalization nonlinearity), and dephased readout (classical features, paying the gap $g$).}
	\label{fig:arch}
	\end{figure}
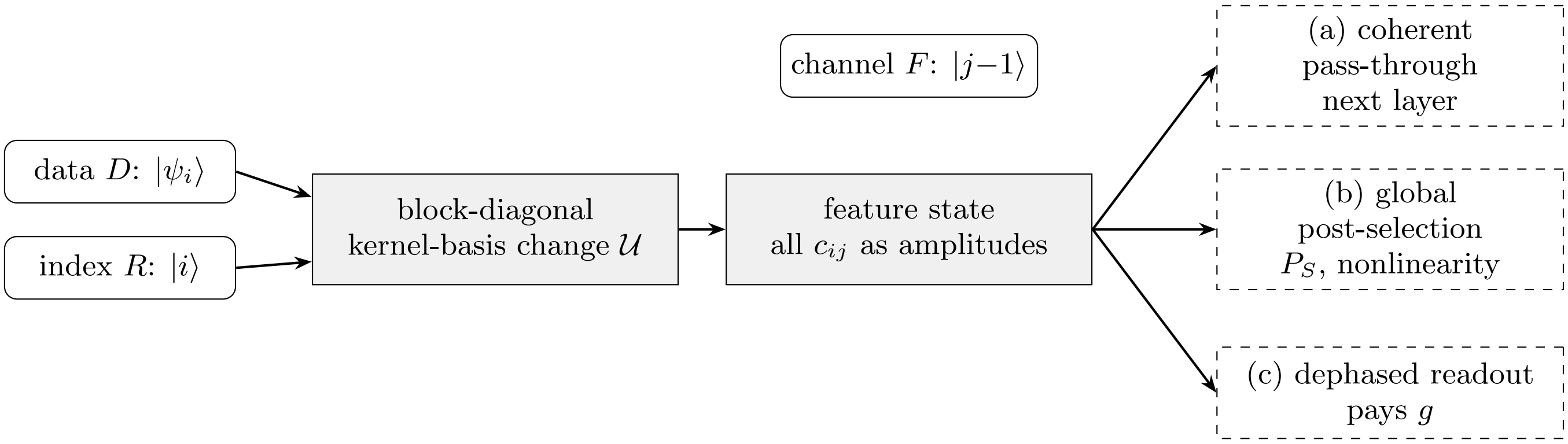

\medskip\noindent\textbf{Three processings.}
\label{sec:interfaces}

	As shown in Fig.~\ref{fig:arch}, we consider three layer-boundary interfaces, whose costs are quantified in Sec.~\ref{sec:coherence}:
	
	(a) \emph{Coherent pass-through.} $|\Psi_{\rm out}\rangle$ is handed to the next layer unmeasured. All \(K\) channels propagate; channel mixing (the analogue of a $1\times1$ convolution) is any unitary $V_F$ on the channel register, $(V_F\otimes I_R)|\Psi_{\rm out}\rangle$, data-independent and free of sampling cost.
	
	(b) \emph{Global post-selection.} Conditioning the channel register on a subset $S$ (e.g., the principal channel $|0\rangle_F$) yields
	\begin{equation}
	|\Psi_S\rangle=\frac{1}{\sqrt{P_S}}\sum_{i}\sqrt{\tilde p_i}\sum_{j\in S}c_{ij}\,|j-1\rangle_F|i\rangle_R,
	\qquad
	P_S=\sum_{i}\tilde p_i\sum_{j\in S}|c_{ij}|^2 .
	\label{eq:postsel}
	\end{equation}
	The conditioning rescales the amplitudes $\sqrt{\tilde p_i}\,c_{ij}$ by $1/\sqrt{P_S}$: an $\ell^2$-normalization nonlinearity obtained without measuring any feature value. The price is the success probability $P_S$, which can be accounted for layer by layer and is amenable to fixed-point oblivious amplitude amplification \cite{bausch2020}. Post-selection is of course a measurement with a classical success/failure flag. Repeat-until-success is a classical control loop. The claim of this architecture is not the absence of classical \emph{control} but the absence of classical \emph{feature values}---no number proportional to $c_{ij}$ is ever read out or re-encoded at an intermediate boundary.
	
	(c) \emph{Dephased readout.} Measuring the channel and index registers returns the joint probabilities $q_{ij}=\tilde p_i|c_{ij}|^2$. Dividing by the known weight $\tilde p_i$ gives $|c_{ij}|^2$ to precision $\varepsilon$ at a total expected cost of $O(|c_{ij}|^2/(\tilde p_i\varepsilon^2))$ runs per feature ($O(1/\varepsilon^2)$ conditional samples) for the variance-adaptive estimator, or $O(1/(\tilde p_i^2\varepsilon^2))$ runs for the distribution-free bound; for $\tilde p_i\sim1/N$ this is $O(N/\varepsilon^2)$. This is the measure-and-re-encode baseline. Its information loss relative to (a) is exactly the dephasing gap in the binary-readout model of Sec.~\ref{sec:coherence}.

\section{Coherence accounting}
\label{sec:coherence}

A layer that uses coherence must account for it. We therefore ask two questions. First, does the index register itself provide a coherence resource? Second, what does it cost to measure a feature and re-encode it at a boundary? The dephasing-gap theory of Refs.~\cite{gapletter} answers both questions exactly within the binary-readout model. The first answer is that the index register is only a classical label, so its coherence is never used. The second answer is that any measure-and-re-encode boundary incurs the information loss characterized by $g$ in that model.

\medskip\noindent\textbf{The index register is a classical label.}

\emph{(index dephasing insensitivity).} Let the input be block diagonal in the index basis, $\rho=\sum_i \tilde p_i\,\rho_i\otimes|i\rangle\langle i|$, and let every layer operation be block-diagonal \eqref{eq:committed}. Then $\rho_{\rm out}$ remains block diagonal in the index basis at every stage, and any readout $M$ block diagonal in the index basis satisfies $\Tr[M\,\Phi_R(\rho_{\rm out})]=\Tr[M\,\rho_{\rm out}]$: the dephasing gap with respect to the index basis vanishes identically, $g_R=0$. This is a direct consequence of the definitions. The purified form \eqref{eq:record} is not block diagonal---it carries coherence between index values---but every block-diagonal readout is insensitive to that coherence, so the purified and mixed forms are operationally equivalent for all block-diagonal readouts. The index register is a classical index. The parallelism it provides costs no coherence, since no computational content is ever stored in index coherence. In the language of Ref.~\cite{gapletter}, every intermediate state of the network is dephasing-insensitive with respect to the index basis under block-diagonal readouts: the architecture \emph{preserves} this insensitivity (block-diagonality in the mixed description) rather than hoping for it. The computation lives entirely in the coherence within each index block (data/channel), to which we now turn.

\medskip\noindent\textbf{Coherence within each index block does the arithmetic.}

The layer's computation is an inner product, and inner products live in interference. Dephase the data register \emph{before} the kernel-basis change \eqref{eq:kernel}. With $\Phi_D$ the computational-basis pinching and the coefficients $w_x^{(j)}=\langle x|\phi_j\rangle$, $a_{i,x}=\sqrt{p_i}\langle x|\psi_i\rangle$ defined above,
\begin{equation}
\langle\phi_j|\Phi_D\bigl(|\psi_i\rangle\langle\psi_i|\bigr)|\phi_j\rangle
=\frac{1}{p_i}\sum_x |w_x^{(j)}|^2|a_{i,x}|^2
\;\stackrel{\mathrm{gen.}}{\neq}\;
\frac{1}{p_i}\Bigl|\sum_x w_x^{(j)*}a_{i,x}\Bigr|^2=|c_{ij}|^2 .
\end{equation}
Equality can occur for special states and kernels; the generic case is the inequality displayed here.
The difference is precisely the cross terms,
\begin{equation}
|c_{ij}|^2-\langle\phi_j|\Phi_D(\psi_i)|\phi_j\rangle
=\frac{1}{p_i}\sum_{x\neq x'}w_x^{(j)*}w_{x'}^{(j)}\,a_{i,x}a_{i,x'}^* .
\label{eq:crossterms}
\end{equation}
For real amplitudes this reduces to the real expression. For complex data, the phase of the cross terms is essential. Two extremes make the point. For $|\phi\rangle=(|0\rangle+|1\rangle)/\sqrt2$ and $|\psi\rangle=(|0\rangle-|1\rangle)/\sqrt2$, the true response is $c=0$ (destructive interference), while the dephased readout reports the spurious value $1/2$. For $|\psi\rangle=(|0\rangle+|1\rangle)/\sqrt2$, the true response $|c|^2=1$ is halved to $1/2$. Dephasing within an index block does not merely lose information. It can produce incorrect responses.

\medskip\noindent\textbf{Channel coherence and the channel register gap.}
\label{sec:flaggap}

After the kernel-basis change, class information is distributed over channel branches, and phase relations between branches carry part of it. Dephasing the channel register at readout costs a gap that is generically positive.

\emph{Example.} We construct a minimal toy model: a two-class dataset with equal priors, where the features of a single patch are mapped to a two-dimensional space, requiring only a one-qubit data register. After the layer, the class-conditional output states are $|\chi_A\rangle=|0\rangle$ and $|\chi_B\rangle=\cos\beta\,|0\rangle+\sin\beta\,|1\rangle$. The Helstrom optimum is $\varepsilon_{\rm coh}=\frac12(1-\sin\beta)$ \cite{helstrom1976}. Dephasing of the channel register in $\{|0\rangle,|1\rangle\}$ gives $\Phi_F(\Delta)=\frac{\sin^2\beta}{2}\bigl(|0\rangle\langle0|-|1\rangle\langle1|\bigr)$, hence $\|\Phi_F(\Delta)\|_1=\sin^2\beta$ and
\begin{equation}
g_F=\frac12\bigl(\sin\beta-\sin^2\beta\bigr),
\qquad
\varepsilon_{\rm deph}=\frac{1-\sin^2\beta}{2} .
\label{eq:flaggap}
\end{equation}
Throughout this example \(0\le\beta\le\pi/2\). At $\beta=\pi/2$ the states are orthogonal and dephasing is harmless, so $g_F=0$. The gap of this family is maximal at $\beta=\pi/6$, where $g_F=1/8$. For general orthogonal pure-state pairs, the maximum $g_F=1/2$ is attained by $(|0\rangle\pm|1\rangle)/\sqrt2$, whose common dephased state is $I/2$. At $\beta=\pi/4$, $\varepsilon_{\rm coh}\approx0.146$ against $\varepsilon_{\rm deph}=0.25$. The coherent pass-through of Sec.~\ref{sec:interfaces}(a) exists precisely because $g_F>0$ generically. The channels must be allowed to interfere downstream.

\emph{(scope of the gap).} The gap \eqref{eq:gap} is defined for binary decisions, while the network's readout may be multi-class. Throughout this paper $g$ is used as a \emph{per-boundary binary surrogate}: applied to the pairwise class differences of the output state, it quantifies what a dephased readout loses for that class pair, and the worked example above is exact in the binary case. A multi-class generalization of the gap law is an open problem.

\medskip\noindent\textbf{Measuring and re-encoding a boundary costs $g$.}

Interface (c) of Sec.~\ref{sec:interfaces} incurs the information loss characterized by $g$ in the binary-readout model at every layer boundary at which features are measured and re-encoded. For an $L$-layer network, the information loss may accumulate per boundary, and each re-encoding additionally repays the data-loading cost. Interface (b) replaces this with the success probabilities $P_S^{(\ell)}$, total overhead $\prod_\ell 1/P_S^{(\ell)}$ (reducible by oblivious amplification \cite{bausch2020}), while keeping the feature map coherent and continuous. The choice between (b) and (c) at each boundary is thus an explicit, computable trade-off: $g^{(\ell)}$ against $P_S^{(\ell)}$.

\medskip\noindent\textbf{No-go: coherent per-item extraction is impossible.}

Interface (a) raises a natural question: can one extract each item's response coherently into a single-qubit pure state, $|c||0\rangle+\sqrt{1-|c|^2}|1\rangle$ (up to a phase), discarding the other branches? This is impossible by any data-independent operation of the form considered below.

\begin{proposition}
\label{prop:nogo}
Fix a data dimension $d\ge3$. There is no fixed (input-independent) unitary or isometry mapping every post-layer state in one index block $|\chi\rangle=c\,|0\rangle_F+\sum_{j\ge2}\alpha_j|j-1\rangle_F$ with $0<|c|<1$ to $(|c||0\rangle+\sqrt{1-|c|^2}|1\rangle)\otimes|\mathrm{aux}\rangle$, up to a global phase, with $|\mathrm{aux}\rangle$ independent of the input.
\end{proposition}

The proof is given in Appendix~\ref{app:nogo}.

Proposition~\ref{prop:nogo} is the structural reason the architecture offers global post-selection and multi-channel pass-through, not per-item extraction. The complement branches are not discarded. They carry $\langle\phi_j|\psi\rangle$ for $j\ge2$, information that no data-independent operation of the form ruled out above can collapse into the response branch. We turn this into an asset in Sec.~\ref{sec:qpcnn}: the complement branches \emph{are} the other channels.

\section{QPCNN: the convolutional realization}
\label{sec:qpcnn}

The general template becomes a convolutional layer when the data items are image patches and the kernel basis is a set of filters. We choose this realization because it makes the multi-channel structure explicit. It also keeps the kernel-basis change data-independent, as the template requires. The layer therefore convolves every patch with every kernel in one block-diagonal query.

\medskip\noindent\textbf{Patches, kernels, and channels.}

For an image with patches $\{a_i\}\subset\mathbb C^d$ (for a square $s\times s$ patch, $d=s^2$; for a non-square or one-dimensional patch, $d$ is the number of pixels or features), the encoding is \eqref{eq:encoding}--\eqref{eq:record} with $i$ the patch (position) index. Choose $K\le d$ orthonormal kernels $w^{(j)}\in\mathbb C^d$, with $\langle w^{(j)}|w^{(j')}\rangle=\delta_{jj'}$, and their kernel states $|\phi_j\rangle=\sum_x w^{(j)}_x|x\rangle$. Here we take $K=d$, so the kernel set is a complete orthonormal basis; $K<d$ gives a partial basis (a partial isometry into a $K$-dimensional channel register); in that case Eq.~\eqref{eq:feature} is sub-normalized, and the discarded $d-K$ components must be retained in an ancilla register (or the layer is restricted to $K=d$, as in all experiments below). Then \eqref{eq:kernel} gives, for patch $i$,
\begin{equation}
U_d|\psi_i\rangle=\sum_{j=1}^{K}c_{ij}|j-1\rangle_F,
\qquad
c_{ij}=\frac{\langle w^{(j)}|a_i\rangle}{\sqrt{p_i}} ,
\label{eq:conv}
\end{equation}
where $\langle w|a\rangle=\sum_x w_x^*a_x$ is the Hermitian inner product. For complex kernels this is a Hermitian correlation; for real data it reduces to the usual dot-product convolution.
One block-diagonal query produces \eqref{eq:feature}: \emph{all patches convolved with all $K$ kernels at once}. The multi-channel structure is endogenous: it is the basis expansion of $U_d$, not an added loop. A classical batched matrix multiplication also returns all $K$ channels of all $N$ patches in one pass, at cost $O(NdK)$. The channel count as such is not a quantum advantage. What has no classical counterpart here is that all channel responses coexist as amplitudes of one state, available for coherent inter-layer processing and for the post-selection nonlinearity of Sec.~\ref{sec:interfaces}. The kernel set $\{|\phi_j\rangle\}$ is the trainable parameter set (a point on the Stiefel manifold). The channel weights \(W_j=\sum_i\tilde p_i|c_{ij}|^2\) are quadratic in the kernel parameters. If the kernels are parameterized by rotation angles with the standard generator spectrum, parameter-shift rules can be used to estimate gradients. Fixed kernel bases require no gradients.

\medskip\noindent\textbf{Feature maps and pooling.}

Projecting the channel register onto channel $j$ returns the coherent feature map
\begin{equation}
|\mathcal F_j\rangle=\sum_i\sqrt{\tilde p_i}\,c_{ij}\,|i\rangle_R,
\qquad
W_j=\langle\mathcal F_j|\mathcal F_j\rangle ,
\end{equation}
an amplitude-encoded image over the position register---the same encoding format as the input, hence chainable. Pooling is post-selection of the index register onto a position subset $S_{\rm pool}$, success probability $\sum_{i\in S_{\rm pool}}\tilde p_i\sum_j|c_{ij}|^2$; stride pooling can alternatively be realized by discarding position qubits---a partial trace, hence a channel rather than a unitary---which preserves the coherences within the retained index blocks exactly when the discarded position values are a function of the retained ones (redundancy), and otherwise pays its own dephasing gap. A $1\times1$ channel-mixing layer is a channel unitary $V_F$, Sec.~\ref{sec:interfaces}(a).

\medskip\noindent\textbf{Multi-layer chaining.}

The output \eqref{eq:feature} has the input format \eqref{eq:record} with channel index adjoined: the next layer treats $(j,i)$ as the new item index, forms sliding windows by translations on the position register $R$, and applies the next block-diagonal kernel-basis change. For non-overlapping windows the translation is the permutation $|i\rangle\mapsto|w(i)\rangle|\mathrm{offset}(i)\rangle$; for overlapping windows it is the weighted fan-out isometry $|i\rangle\mapsto(1/\sqrt{n_i})\sum_{w\ni i}|w\rangle|\mathrm{offset}(w,i)\rangle$, with $n_i$ the number of windows containing position $i$ (position-dependent at the boundary). The two-layer experiment forms its windows by memory reuse and does not model this step. At chosen layer boundaries, a global post-selection \eqref{eq:postsel} injects the normalization nonlinearity; the final layer is read out by measurement. At no intermediate point does a feature value exist as a classical number: the quantum--classical--quantum round trip is absent by construction.

\section{Complexity accounting}
\label{sec:complexity}

A complete resource accounting is essential for proposals of this kind. Let \(N\) denote the number of patches, \(d\) the patch dimension (\(\lceil\log_2 d\rceil\) data qubits), and \(L\) the number of layers.

(i) \emph{State preparation.} The batch state \eqref{eq:record} is an amplitude encoding of $Nd$ numbers; general preparation costs $O(Nd)$ one- and two-qubit gates (standard amplitude-encoding bounds), reducible for structured (sparse, low-rank, smooth) data. This cost is paid \emph{once per network evaluation}, not once per layer---this is the entire point of the framework. A classical CNN also reads its $Nd$ inputs once; the comparison is therefore between a one-time quantum state-preparation cost and a one-time classical memory read. These are not identical resources---state preparation is the harder operation on current hardware---and we do not count the classical read as zero. The claim is that the quantum network pays this cost once while the measure-and-re-encode baseline pays it at each hybrid boundary.

(ii) \emph{Layer evolution.} One block-diagonal query \eqref{eq:committed} is a controlled unitary with index-register control. In the worst case, its cost is $O(N)$ times the cost per index block $O(\mathrm{poly}\, d)$. When the blocks share a common structure, the control overhead is at most $O(\log N)$; when $U_i\equiv U_d$ it is trivial. A concrete example is translation-invariant kernels, for which $U_i=U_d$ for all $i$. In that case the index control is trivial and the query is a single $U_d$ on $D$ applied in superposition, that is, one kernel-evaluation depth for the whole image.

(iii) \emph{Post-selection.} Boundaries using interface (b) cost the factor $1/P_S^{(\ell)}$ in repetitions, or a quadratic improvement in repetition scaling with oblivious amplitude amplification \cite{bausch2020}. These probabilities are not free parameters of the analysis. They are fixed by the data ensemble.

\begin{proposition}[Spectral law of the success probability]
\label{prop:pspec}
For a layer with unit-norm orthonormal kernels $\{w^{(j)}\}\subset\mathbb C^d$ and patches $\{a_i\}\subset\mathbb C^d$, the success probability of channel post-selection onto channel $j$ is
\begin{equation}
P_j=\frac{\sum_i|\langle w^{(j)}|a_i\rangle|^2}{\sum_i\|a_i\|^2},
\label{eq:pspec}
\end{equation}
the fraction of total patch energy along kernel $j$. Let $M=\sum_i a_i a_i^\dagger$ be the (uncentered) Hermitian second-moment matrix of the patch ensemble, with real eigenvalues $\lambda_1\ge\cdots\ge\lambda_d$. If the kernel basis is the eigenbasis of $M$, then $P_j=\lambda_j/\sum_{k=1}^{d}\lambda_k$ exactly. When the patches are mean-centered, $M/(N-1)$ is the Hermitian covariance matrix and this basis is complex PCA; in general the exact statement concerns the second-moment eigenbasis. For i.i.d.\ patch ensembles with finite fourth moments, and for any channel whose eigenvalue remains simple (in particular the principal channel with a positive spectral gap), $P_j$ converges to an $N$-independent constant as the patch count grows, with fluctuations $O(1/\sqrt N)$. For real data, $|\langle w^{(j)}|a_i\rangle|^2=(\vec w^{(j)}\!\cdot\vec a_i)^2$, so the real case is recovered.
\end{proposition}

The proof is given in Appendix~\ref{app:pspec}.

The post-selection overhead per layer is therefore a \emph{spectral property of the data}, not a function of the image size. Numerics on smoothed synthetic images with a basis learned from a disjoint training ensemble and frozen give \(P_1=0.790\pm0.071\) for the principal channel, and---crucially for chaining---the post-selected feature map remains a smooth image, so the second layer inherits the same behavior: \(P_2=0.834\pm0.070\), joint overhead \(1/(P_1P_2)\approx1.55\) (Sec.~\ref{sec:num}). The exponential-cost concern for post-selection is thus quantified at the level of the data's spectrum: the overhead is exponential only in the number of post-selected \emph{boundaries}, with an \(O(1)\) base fixed by kernel--data alignment. Alignment of the kernel basis with the data's second-moment eigenbasis is what can yield the \(O(1)\) overhead; whether gradient training finds such a basis is a separate question.

(iv) \emph{Readout.} The final classical readout requires $O(1)$ features. It takes $O(1/\varepsilon^2)$ samples to reach precision $\varepsilon$, or $O(1/\varepsilon)$ with amplitude estimation.

(v) \emph{Comparison.} The convolution arithmetic of a classical CNN requires $O(NdK)$ multiply--adds per layer. Activations, pooling, and memory access add further costs. Per-neuron coherent networks \cite{tacchino2020} require all nodes simultaneously on hardware, with the qubit count scaling with the total neuron count. The present architecture pays $O(Nd)$ preparation once, $\lceil\log_2 d\rceil+\lceil\log_2 N\rceil$ qubits per layer with register reuse, and post-selection factors at chosen boundaries only. For unstructured classical data we claim no net asymptotic advantage: the claims there are the removal of the per-layer measure-and-re-encode cost $g^{(\ell)}$ and of re-encoding, and an exact accounting of what remains. For a bounded hard subfamily of structured data, however, a query-complexity separation is provable:

\begin{proposition}[Query separation on circuit-structured data]
\label{prop:advantage}
Let the data family consist of $N$-patch images whose patch map $i\mapsto a_i$ is generated by an explicit classical circuit of size $s$ acting on the position index, given in the standard query model: classically, one query evaluates the circuit at one position; quantumly, one query evaluates it on a superposition, so the batch state \eqref{eq:record} costs $O(s+d\,\mathrm{polylog}\,d)$ gates. Fix a unit kernel $w\in\mathbb C^d$ with $d\ge2$, and assume the patches are normalized, $\|a_i\|=1$. Consider the threshold decision on the mean response $\bar m=N^{-1}\sum_i\langle w|a_i\rangle$: decide $|\bar m|\ge\Delta_0$ versus $|\bar m|\le\Delta_1$, promised $\Delta_0-\Delta_1=\delta>0$. Then:
(a) the QPCNN layer decides the problem with $O\bigl((s+d\,\mathrm{polylog}\,d)/\delta\bigr)$ gates---the amplitude of $|\Psi_{\rm out}\rangle$ on the principal channel and the uniform index state is $\bar m$, with modulus $|\bar m|$; amplitude estimation resolves the modulus in $O(1/\delta)$ queries;
(b) let \(0<\delta<1\), let \(C>0\) be a sufficiently large constant, \(N\ge C/\delta^2\), \(k_\pm=\lfloor N(1/2\pm\delta/2)\rfloor\), and \(\delta_N=(k_+-k_-)/N=\Theta(\delta)\). For \(0<\delta\le1/4\), the subfamily with exactly \(k_+\) or \(k_-\) ones among the \(N\) responses, uniformly permuted, and thresholds \(\Delta_0=k_+/N\), \(\Delta_1=k_-/N\), has the following property: any classical randomized algorithm---with query access only to the patch map, i.e.\ choosing a position and evaluating the generating circuit there---needs \(\Omega(1/\delta_N^2)=\Omega(1/\delta^2)\) queries; for larger \(\delta\) the same bound is trivial up to constants. For constant $\delta$, the block subfamily with \(k=\lfloor\delta N\rfloor\) ones on an arbitrary \(k\)-subset versus all zeros, and thresholds \(\Delta_0=k/N\), \(\Delta_1=0\), forces \(\Omega(N)\) deterministic queries in the worst case. Part (a) applies with the actual gap of either subfamily; since both gaps are \(\Theta(\delta)\), the quoted scalings remain unchanged. The quantum advantage over the randomized baseline is therefore quadratic in \(1/\delta\), and over the deterministic baseline it holds in the regime \(1/\delta\ll N\), where \(O(1/\delta)\) queries remain far below \(\Omega(N)\).
\end{proposition}

The proof is given in Appendix~\ref{app:query}.

This is a standard amplitude-estimation separation stated in the query model. The \(K\) response amplitudes for \(K\) kernels coexist in one state, while a classical randomized estimate of all \(K\) mean responses costs \(K\) times the single-kernel samples. For fixed \(K\), this is a constant-factor compounding, not an asymptotic advantage in \(K\).

\section{Numerical experiments}
\label{sec:num}

We verify Proposition~\ref{prop:pspec} and the chaining behavior by noiseless amplitude-level classical emulation of the layer's amplitude arithmetic. This emulates the ideal state amplitudes, not a gate-level circuit. The numerical experiments use real-valued images, the special case \(a_i\in\mathbb R^d\) in which the Hermitian inner product reduces to the dot product and \(M\) is real symmetric. The complex case is covered by the general formulas of Sec.~\ref{sec:framework}. Patch ensembles: white-noise and locally smoothed Gaussian synthetic images, \(2\times2\) patches at stride 1. For the figure, the basis is learned on 100 training images per size and evaluated on 100 held-out test images; for the \(8\times8\) statistics below, 200 training and 200 test images are used. The two bases are the second-moment eigenbasis of Proposition~\ref{prop:pspec} and the centered-PCA basis. For the centered-PCA basis the patches are mean-centered with the training-ensemble mean before the basis is applied and the channel probabilities are evaluated.

(i) \emph{Closed form.} The spectral law \eqref{eq:pspec} agrees with the direct amplitude sums to machine precision (relative deviations at the \(10^{-15}\) level) at every size tested ($N=25$ to $961$ patches).

\begin{figure}[t]
\centering
\includegraphics[width=0.55\columnwidth]{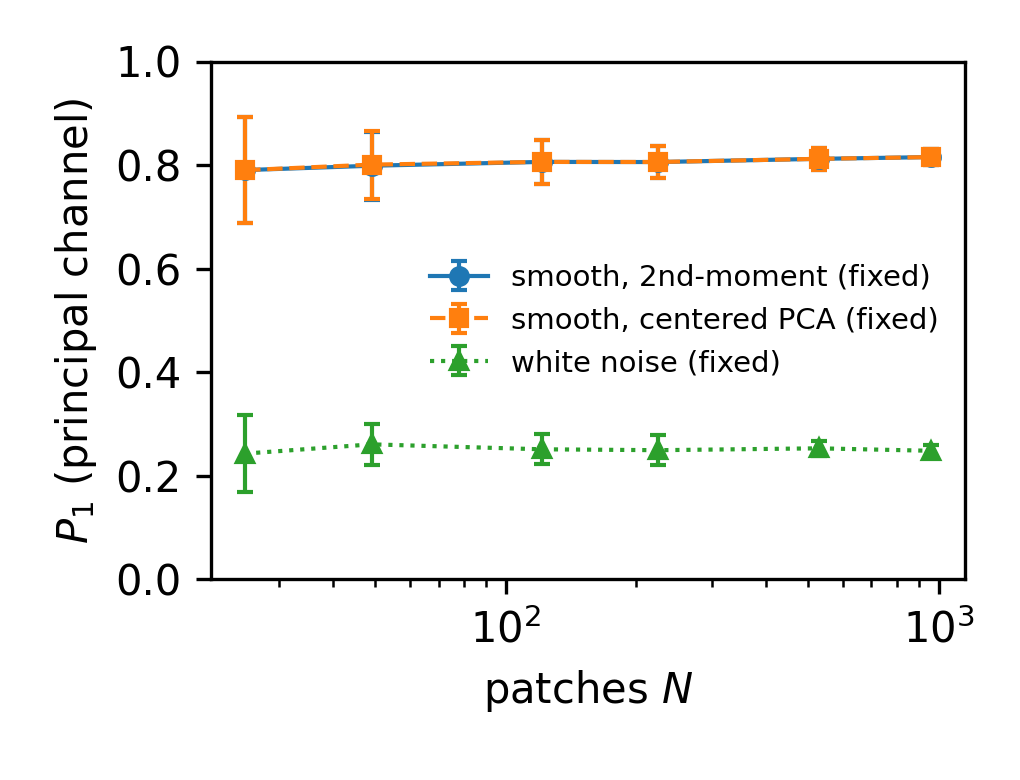}
\caption{Principal-channel post-selection probability $P_1$ versus patch count $N$, for a basis learned on a disjoint training ensemble and frozen (mean $\pm$ std over 100 held-out test images per size). Fixed aligned bases (second-moment; centered PCA) stabilize at $P_1\approx0.8$ for smoothed synthetic images and $\approx0.25$ for white noise, illustrating the $N$-independence of Proposition~\ref{prop:pspec}. The shrinking error bars are the $O(1/\sqrt N)$ fluctuations.}
\label{fig:psn}
\end{figure}

(ii) \emph{$N$-independence.} For white-noise images, $P_j\to1/K=0.25$ per channel, as predicted for a flat spectrum. For smoothed synthetic images with aligned kernels, the channel probabilities track the patch second-moment spectrum and stabilize at $N$-independent values; the principal channel settles at $P_1\approx0.8$ (Fig.~\ref{fig:psn}). The two fixed bases give ensemble-average \(P_1\) values that differ by less than \(10^{-2}\) at \(N\ge25\); the largest per-image difference in the \(8\times8\), 200-image test ensemble (seed 20261027) was approximately \(0.044\).

(iii) \emph{Ensemble statistics.} Over 200 held-out smoothed synthetic \(8\times8\) images (\(N=49\)), with the basis learned on a disjoint training ensemble: second-moment basis \(P_1=0.790\pm0.071\) (range \([0.568,0.934]\)); centered-PCA basis \(P_1=0.788\pm0.070\) (range \([0.575,0.930]\)); for the second-moment basis, the remaining channels carry on average \(0.085\), \(0.087\), and \(0.038\), respectively.

(iv) \emph{Two-layer chaining.} Feeding the post-selected principal-channel feature map into a second layer of the same form over 200 held-out images (second-moment basis): \(P_1=0.790\pm0.071\), \(P_2=0.834\pm0.070\); the joint overhead \(1/(P_1P_2)\) has mean \(1.55\) and median \(1.49\) (centered PCA: \(P_1=0.788\pm0.070\), \(P_2=0.833\pm0.068\), overhead mean \(1.56\), median \(1.50\)). The post-selected feature map remains a smooth image, so the spectral concentration survives chaining.

(v) \emph{Alignment matters.} A basis learned from a disjoint training ensemble and then frozen transfers to held-out images with \(P_1\approx0.79\); a basis not aligned with the data need not yield a comparable \(P_1\). Whether gradient training finds such a basis is a separate question; the present experiment uses the second-moment/PCA basis as the aligned reference.

\medskip\noindent\textbf{Six-qubit pyqpanda demonstration.}
\label{sec:mnist}

 Images are center-cropped (a \(20\times20\) central crop) and block-averaged in \(5\times5\) blocks to \(4\times4\), giving \(N=4\) non-overlapping \(2\times2\) patches (\(d=4\), two data qubits). With \(K=4\) channels (two channel-register qubits) and two index qubits, the layer is a six-qubit circuit. Applying amplitude encoding, the product kernel \(R_y(t_0)\otimes R_y(t_1)\), and two SWAP gates yields the state
\begin{equation}
|\Psi_{\rm out}\rangle=\sum_{i=1}^{4}\sum_{j=1}^{4}\sqrt{\tilde p_i}\,c_{ij}\,|j-1\rangle_F|i\rangle_R|00\rangle_D ,
\label{eq:outtensor}
\end{equation}
with 16 nonzero amplitudes. Each convolution result $c_{ij}$ appears in an output amplitude with known weight $\sqrt{\tilde p_i}$; the layer boundary produces no classical feature vector. Each patch is shifted by \(0.02\) to avoid zero-norm patches; the raw-pixel baseline uses the unshifted downsampled pixels.

\begin{table}[t]
\caption{Full-state verification of the six-qubit pyqpanda layer for a representative \(4\times4\) image. The output state has 64 amplitudes; the 16 amplitudes in the data-register-\(|00\rangle\) block are \(\sqrt{\tilde p_i}c_{ij}\) for all four patches and four channels. The comparison is against the amplitude-level tensor, not against a classification label.}
\label{tab:mnist}
\begin{ruledtabular}
\begin{tabular}{lc}
statevector length & 64 \\
nonzero convolution amplitudes & 16 (\(4\) patches \(\times\) \(4\) channels) \\
max \(|\psi_{\rm pyqpanda}-\psi_{\rm ref}|\) & \(3.2\times10^{-16}\) \\
fidelity & \(1.000000000000\) \\
\end{tabular}
\end{ruledtabular}
\end{table}

The check extracts the full 64-amplitude statevector, not the marginal over the channel register, and compares it with the amplitude-level tensor \eqref{eq:outtensor}. The nonzero block has exactly 16 amplitudes, the maximum deviation is \(3.2\times10^{-16}\), and the fidelity is unity within the displayed 12 decimals. This is the sense in which the layer outputs quantum data: all convolution results are present as amplitudes, ready to be consumed by the next layer without measurement or re-encoding.

A downstream nearest-centroid head on the channel-register marginal probabilities (exact, noiseless statevector) is fitted on the training split; the \((t_0,t_1)\) pair is selected there from a \(5\times5\) grid over \([0,\pi/2]^2\), and the head gives \(0.93\pm0.04\) (0-vs-1) and \(0.88\pm0.05\) (3-vs-5) over five 40/20 splits (mean \(\pm\) population SD, \(n=5\)). For reference, the raw-pixel baseline gives \(0.97\pm0.04\) and \(0.89\pm0.06\). 

\emph{Two-layer boundary comparison (amplitude level).} The six-qubit study is single-layer. However, the architecture's claim concerns the boundary. To test the boundary at a larger scale, we performed a separate amplitude-level two-layer study on \(8\times8\) images (a \(24\times24\) central crop averaged in \(3\times3\) blocks and rescaled by 9). Layer 2 acts on \(2\times2\) windows of the four \(7\times7\) feature maps with the same number of parameters in both variants. The layer-1 output is the full amplitude \(x_{ji}=R_{ji}/\sqrt S\), so the channel weights are retained. The coherent variant passes \(x\) to layer 2. Layer 2 applies its kernel basis to the \(2\times2\) windows and normalizes each (input-channel, kernel) response field over the 36 window positions, i.e.\ it reads out the 16 conditional feature maps defined in Sec.~\ref{sec:qpcnn}. This is a classical amplitude-level readout of the coherent tensor, not the joint post-selection of Eq.~\eqref{eq:postsel}; interpreted as a physical post-selection, the 16 conditional maps would require their success probabilities and repetition budget, which the present comparison does not model. In contrast, the hybrid variant measures \(|x|^2\) and re-encodes the magnitudes \(|x|\). Therefore layer 2 sees no phases (for real MNIST, no signs). We use seeds 11, 22, 33. In each run, the first 4000 training and first 1000 test images are used, the two variants share initialization and minibatch order, and training runs for 15 epochs with analytic gradients, minibatches of size 128, learning rate 0.05, an $L_2$ penalty of $10^{-4}$, and QR re-orthonormalization of the two kernel matrices after each step; the readout matrix is initialized at scale 0.005. For 0-vs-1, the coherent model reaches \(99.87\pm0.12\%\) and the hybrid reaches \(99.90\pm0.10\%\). For 3-vs-5, the corresponding values are \(92.03\pm0.71\%\) and \(91.13\pm0.81\%\). The quoted errors are sample standard deviations with \(n=3\). Coherent minus hybrid is \(0,0,-0.1\) percentage points on 0-vs-1 and \(+1.0,+0.8,+0.9\) points on 3-vs-5. Thus no loss exceeds \(0.1\) percentage point in six runs, and we do not claim an accuracy advantage.

The hybrid variant additionally re-encodes the \(7\times7\times4\) feature map at the boundary. This is an \(O(Nd)\) state-preparation step with 196 amplitudes per image, and it incurs the information loss characterized by \(g\) in the binary-readout model of Sec.~\ref{sec:coherence}. In contrast, the coherent variant avoids both costs. We therefore conclude that, on this task and at this scale, full coherent inter-layer data shows no accuracy loss greater than \(0.1\) percentage point in these runs and removes the per-boundary re-encoding overhead. However, an accuracy \emph{advantage} is not claimed. The limitations are binary tasks, \(N=49\) patches, classical amplitude-level emulation rather than a gate-level circuit simulation, and the absence of noise or finite-shot sampling. The two-layer study supports stable coherent chaining in this amplitude-level model; it does not verify the physical joint post-selection or a gate-level multi-layer circuit. The fixed-basis spectral experiment supports the \(O(1)\) post-selection overhead. The six-qubit study supports the conclusion that the output state carries the full convolution tensor.

\section{Conclusion}
\label{sec:conclusion}

We have turned the index-register framework and the dephasing-gap theory of one-shot decisions into a general template for quantum neural layers: parallelism lives in a classical index register, arithmetic lives in coherence within each index block, and layer boundaries never require a classical feature value. QPCNN is its convolutional realization, and it makes the template's three central features concrete.

First, the layer preserves quantum data. A single block-diagonal query performs the one-shot full convolution: all \(N\) patches are convolved with all \(K\) kernels at once, and the complete \(N\times K\) convolution tensor is returned as amplitudes of one state. The output is already a quantum feature map, ready for the next layer without measurement or re-encoding; no classical feature value appears at the boundary.

Second, the coherence accounting is exact within the stated binary-readout model. The layer never uses index coherence; coherent per-item extraction in the stated fixed-unitary/isometry form is impossible for \(d\ge3\) (Proposition~\ref{prop:nogo}); measure-and-re-encode incurs the information loss characterized by \(g\); and the post-selection overhead is a spectral property of the data (Proposition~\ref{prop:pspec}).

Third, the framework is not specific to QPCNN. QPCNN is one---the convolutional---realization of a template that applies to block-diagonal neural layers more generally: the index register supplies parallelism, the data and channel registers carry the arithmetic, and the same accounting determines where coherence is used and what it costs at each boundary. Other layer types can be instantiated within the same framework, with the same guarantees and the same bookkeeping.

A distinctive structural advantage of QPCNN is that patch decomposition reduces the complexity of the layer unitary. A global convolution over \(N\) patches of dimension \(d\) would act on an \(Nd\)-dimensional space, so a generic unitary on that space has \(O(N^2d^2)\) parameters and a correspondingly costly design and compilation. The block-diagonal record replaces this by \(N\) independent \(d\)-dimensional blocks, with \(O(Nd^2)\) parameters; when the kernel basis is shared across patches, the layer reduces to a single local \(U_d\) acting on the data register, while the index register supplies parallelism without a controlled global convolution. This does not remove the one-time \(O(Nd)\) state-preparation cost. It does, however, replace a global \(Nd\)-dimensional layer unitary by a local \(d\)-dimensional one---the precise sense in which the architecture reduces unitary design and compilation complexity and remains extensible beyond the convolutional case.

\begin{acknowledgments}
This work is supported by the National Natural Science Foundation of China (NSFC) under Grant No.W2433037, the Natural Science Foundation of Anhui Province under Grant Nos. 2508085ZD001 and 2408085QA002, Scientific Research Projects of Anhui Provincial Department of Education under Grant Nos. 2025AHGXZK20126 and 2025AHGXZK50054.
\end{acknowledgments}

\appendix

\section{Proof of the no-go proposition}
\label{app:nogo}

We prove Proposition~\ref{prop:nogo}. Let \(d\ge3\), and let \(V\) be a fixed unitary or isometry on the post-layer sector that does not depend on the input. Suppose, for contradiction, that for every state
\begin{equation}
	|\chi\rangle=c\,|0\rangle_F+\sum_{j\ge2}\alpha_j|j-1\rangle_F,
	\qquad 0<|c|<1,
\end{equation}
it produces
\begin{equation}
	V|\chi\rangle=e^{i\varphi(\chi)}
	\left(|c|\,|0\rangle+\sqrt{1-|c|^2}\,|1\rangle\right)\otimes|\mathrm{aux}\rangle,
\end{equation}
up to a global phase, with \(|\mathrm{aux}\rangle\) independent of \(|\chi\rangle\).

Because \(d\ge3\), the complement of \(|0\rangle_F\) has dimension \(d-1\ge2\). We can therefore choose two orthonormal complement vectors \(|\alpha\rangle\) and \(|\alpha'\rangle\) with \(\langle\alpha|\alpha'\rangle=0\). Define
\begin{equation}
	|\chi\rangle=c\,|0\rangle+\sqrt{1-|c|^2}\,|\alpha\rangle,
	\qquad
	|\chi'\rangle=c\,|0\rangle+\sqrt{1-|c|^2}\,|\alpha'\rangle .
\end{equation}
Both states are normalized and have the same \(|c|\). Their overlap is
\begin{equation}
	\langle\chi|\chi'\rangle
	=|c|^2+(1-|c|^2)\langle\alpha|\alpha'\rangle
	=|c|^2 .
\end{equation}
By assumption, both are mapped to the \emph{same} target state, up to a global phase. Therefore
\begin{equation}
	\left|\langle V\chi|V\chi'\rangle\right|=1 .
\end{equation}
A unitary or isometry preserves the modulus of the overlap, so
\begin{equation}
	|c|^2=\left|\langle\chi|\chi'\rangle\right|=1,
\end{equation}
which contradicts \(0<|c|<1\). Hence no fixed data-independent operation of the stated form exists.

The condition \(d\ge3\) is used only to ensure a two-dimensional complement. For \(d=2\), the complement is one-dimensional and the argument does not apply. The proof does not depend on the particular values of the complement amplitudes. It only uses the existence of two orthogonal complement directions with the same \(|c|\). This is why the complement branches cannot be collapsed into a single response qubit by a data-independent operation of the form ruled out in Proposition~\ref{prop:nogo}, and why the architecture keeps them as separate channels.

\section{Proof of the spectral law}
\label{app:pspec}

We prove Proposition~\ref{prop:pspec}. Write
\begin{equation}
	p_i=\|a_i\|^2,\qquad
	\tilde p_i=\frac{p_i}{\sum_{k}p_k},
	\qquad
	|\psi_i\rangle=\frac{1}{\sqrt{p_i}}\sum_x a_{i,x}|x\rangle .
\end{equation}
The channel amplitude is
\begin{equation}
	c_{ij}=\langle w^{(j)}|\psi_i\rangle
	=\frac{1}{\sqrt{p_i}}\sum_x w_x^{(j)*}a_{i,x},
\end{equation}
and the probability of post-selecting channel \(j\) is
\begin{equation}
	P_j=\sum_i \tilde p_i\,|c_{ij}|^2 .
\end{equation}
Substituting the two expressions gives
\begin{equation}
	P_j
	=\sum_i\frac{p_i}{\sum_k p_k}\frac{1}{p_i}
	\left|\sum_x w_x^{(j)*}a_{i,x}\right|^2
	=\frac{\sum_i|\langle w^{(j)}|a_i\rangle|^2}{\sum_i\|a_i\|^2},
\end{equation}
which is Eq.~\eqref{eq:pspec}.

Now define the uncentered second-moment matrix
\begin{equation}
	M=\sum_i a_i a_i^\dagger .
\end{equation}
Its trace is \(\Tr M=\sum_i\|a_i\|^2\), and the numerator is
\begin{equation}
	\sum_i|\langle w^{(j)}|a_i\rangle|^2
	=\sum_i w^{(j)\dagger}a_i a_i^\dagger w^{(j)}
	=w^{(j)\dagger}M w^{(j)} .
\end{equation}
Therefore
\begin{equation}
	P_j=\frac{w^{(j)\dagger}M w^{(j)}}{\Tr M},
\end{equation}
which is the Rayleigh quotient of \(M\) along \(w^{(j)}\).

If the kernel basis is the eigenbasis of \(M\), then \(M w^{(j)}=\lambda_j w^{(j)}\), and
\begin{equation}
	P_j=\frac{\lambda_j}{\Tr M}
	=\frac{\lambda_j}{\sum_{k=1}^{d}\lambda_k}.
\end{equation}
This proves the eigenbasis statement.

For mean-centered patches, define
\begin{equation}
	\bar a=\frac{1}{N}\sum_i a_i,\qquad
	a_i'=a_i-\bar a,\qquad
	M_c=\sum_i a_i' a_i'^\dagger .
\end{equation}
Then \(M_c/(N-1)\) is the Hermitian covariance matrix. The exact spectral statement for centered PCA uses \(M_c\), not \(M\). The two matrices differ by a rank-one term,
\begin{equation}
	M=M_c+N\bar a\bar a^\dagger,
\end{equation}
so their spectra coincide only when \(\bar a=0\). Their eigenbases can coincide in special cases, for example when \(\bar a\) is an eigenvector of \(M_c\), but the eigenvalues still differ unless \(\bar a=0\). This is why the paper distinguishes the uncentered second-moment eigenbasis from centered PCA.

For i.i.d.\ patches, the law of large numbers gives
\begin{equation}
	\frac{1}{N}M\;\longrightarrow\;\mathbb E[a a^\dagger]
\end{equation}
entrywise. The eigenvalues of a Hermitian matrix depend continuously on its entries. The eigenvectors, or more generally the spectral projectors, are continuous where the corresponding eigenvalue is simple. For the principal channel we assume a positive spectral gap. Under this gap and finite moments, \(P_j\) converges to an \(N\)-independent constant, and the delta method gives \(O(1/\sqrt N)\) fluctuations.

For real data, \(w^{(j)*}=w^{(j)}\) and \(a_i^*=a_i\), so
\begin{equation}
	|\langle w^{(j)}|a_i\rangle|^2
	=\left(\sum_x w_x^{(j)}a_{i,x}\right)^2
	=(\vec w^{(j)}\!\cdot\vec a_i)^2,
\end{equation}
and the real case is recovered.

Finally, \(P_j\) depends on the kernel basis. For a general orthonormal basis, \(P_j\) is the diagonal entry \(w^{(j)\dagger}M w^{(j)}/\Tr M\), not the eigenvalue fraction. The eigenvalues \(\lambda_j/\Tr M\) are the values of \(P_j\) only in the eigenbasis. A rotated basis generally gives different \(P_j\), although \(\sum_{j=1}^{K}P_j\le1\), with equality when \(K=d\).

\section{Proof of the query separation}
\label{app:query}

We prove Proposition~\ref{prop:advantage}. The proof has three parts: the quantum upper bound, the classical randomized lower bound, and the classical deterministic lower bound. We work in the standard query model stated in the proposition.

\medskip\noindent\textbf{Quantum upper bound.}
The generator is a classical circuit \(G\) of size \(s\) acting on the position index. On a basis position \(|i\rangle\), it produces the patch,
\begin{equation}
	G|i\rangle|0\rangle=|i\rangle|a_i\rangle .
\end{equation}
A classical query evaluates \(G\) at one position. A quantum query applies \(G\) to a superposition of positions. The uniform index superposition used below is prepared by the algorithm, not by the QPCNN layer; the layer itself remains block diagonal and does not use index coherence. The projection onto \(|0\rangle_F|+\rangle_R\) used by amplitude estimation is not block diagonal in the index basis, so the algorithm does use index coherence at readout; the layer itself never does. Therefore one quantum query prepares
\begin{equation}
	\frac{1}{\sqrt N}\sum_i |i\rangle|a_i\rangle
\end{equation}
Amplitude encoding of the \(d\)-dimensional patch costs \(O(d\,\mathrm{polylog}\,d)\) additional gates, so the batch state costs \(O(s+d\,\mathrm{polylog}\,d)\) gates.

Apply the QPCNN layer with the unit kernel \(w\). For normalized patches, \(\tilde p_i=1/N\), \(p_i=1\), and \(c_{i1}=\langle w|a_i\rangle\). The amplitude on the principal channel and the uniform index state is
\begin{equation}
	\frac{1}{\sqrt N}\sum_i \sqrt{\tilde p_i}\,c_{i1}
	=\frac{1}{N}\sum_i\langle w|a_i\rangle
	=\bar m .
\end{equation}
Its modulus is \(|\bar m|\). Standard amplitude estimation estimates this modulus to additive precision \(\delta/4\) with \(O(1/\delta)\) applications of the layer circuit and its inverse. Combining this with the state-preparation cost gives
\begin{equation}
	O\!\left(\frac{s+d\,\mathrm{polylog}\,d}{\delta}\right)
\end{equation}
gates, which proves part (a).

\medskip\noindent\textbf{Admissible hard subfamilies.}
For \(d\ge2\), choose a unit vector \(w_\perp\perp w\). For any \(r_i\in[0,1]\), the patch
\begin{equation}
	a_i=r_i\,w+\sqrt{1-r_i^2}\,w_\perp
\end{equation}
has unit norm and response \(\langle w|a_i\rangle=r_i\). Therefore both subfamilies below are admissible.

\medskip\noindent\textbf{Classical randomized lower bound.}
Let \(0<\delta<1\), \(N\ge C/\delta^2\), and \(k_\pm=\lfloor N(1/2\pm\delta/2)\rfloor\). Consider a uniformly random permutation of \(k_+\) ones and \(N-k_+\) zeros (high instance), or of \(k_-\) ones and \(N-k_-\) zeros (low instance). The means are exactly \(k_\pm/N\), and the gap is \(\delta_N=(k_+-k_-)/N=\Theta(\delta)\).

A \(q\)-query adaptive algorithm sees \(q\) samples without replacement. By Yao's principle, it suffices to bound the success probability of deterministic algorithms on a distribution over inputs; we use the two-point distribution above. Assume \(0<\delta\le1/4\). Condition on a history with \(a\) ones and \(b\) zeros. Under the high and low instances, the conditional probability that the next queried position is one is \((k_\pm-a)/(N-a-b)\). For \(q\le N/4\), the difference between these two probabilities is at most
\begin{equation}
	\frac{|k_+-k_-|}{N-a-b}
	\le \frac{\delta_N}{1-q/N}
	=O(\delta).
\end{equation}
Since \(q\le N/4\) and \(\delta\le1/4\), the conditional probabilities are bounded away from \(0\) and \(1\) (for example, between \(1/8\) and \(5/6\)). The Kullback--Leibler divergence between the two conditional Bernoulli laws is therefore \(O(\delta^2)\). By the chain rule for adaptive transcripts, the KL divergence between the transcript distributions is \(O(q\delta^2)\).

Consider the equal mixture of the high and low instances. Pinsker's inequality gives
\begin{equation}
	P_{\rm succ}\le \frac12+\frac12\sqrt{\frac12\,D_{\rm KL}(P_+\|P_-)}.
\end{equation}
With \(D_{\rm KL}=O(q\delta^2)\), choosing \(q\le c/\delta^2\) with \(c\) sufficiently small makes \(P_{\rm succ}\le2/3\). Hence any test with success probability at least \(2/3\) needs \(q=\Omega(1/\delta^2)\). The condition \(N\ge C/\delta^2\) ensures that \(q\le N/4\) in the relevant range. This proves the randomized lower bound.

\medskip\noindent\textbf{Classical deterministic lower bound.}
For constant \(\delta\), set \(k=\lfloor\delta N\rfloor\). The high instance has \(r_i=1\) on an arbitrary \(k\)-subset \(S\) and \(r_i=0\) elsewhere, with mean \(k/N\). The low instance has \(r_i=0\) everywhere, with mean zero. The threshold gap is \(k/N=\delta-O(1/N)=\Theta(\delta)\).

A deterministic algorithm chooses its queries as a function of the previous answers. If it makes \(q<N-k+1\) queries, the complement of the queried set has at least \(k\) positions, so there is a \(k\)-subset \(S\) disjoint from all queried positions. On that \(S\), both instances answer zero at every queried position, and the transcripts coincide. Therefore the algorithm cannot decide the problem without querying \(\Omega(N)\) positions in the worst case. The subset \(S\) is arbitrary, not necessarily contiguous. This proves the deterministic lower bound.

\medskip\noindent\textbf{Scope.}
This is a query-complexity separation. It compares algorithms that access the data through the generator circuit. It is not a gate-count separation against a classical CNN that reads the full input once. If the full input is already in classical memory, a classical algorithm can evaluate the mean exactly at cost \(O(Ns)\), and the query advantage does not apply. The \(K\) response amplitudes for \(K\) kernels coexist in one quantum state, while a classical randomized estimate of all \(K\) mean responses costs \(K\) times the single-kernel samples. For fixed \(K\), this is a constant-factor compounding; it is not an asymptotic advantage in \(K\).

\end{document}